\documentclass[11pt,a4paper]{article}

\usepackage[utf8]{inputenc}
\usepackage[T1]{fontenc}
\usepackage{lmodern}
\usepackage{geometry}
\usepackage{graphicx}
\usepackage{amsmath,amssymb}
\usepackage{booktabs}
\usepackage{multirow}
\usepackage{array}
\usepackage{float}
\usepackage{caption}
\usepackage{subcaption}
\usepackage{xurl}
\usepackage{hyperref}
\usepackage[numbers,sort&compress]{natbib}
\usepackage{tabularx}
\usepackage{orcidlink}
\hypersetup{
    colorlinks=true,
    linkcolor=blue,
    citecolor=blue,
    urlcolor=blue
}

\title{
Comparative Evaluation of CNN, CNN–LSTM, and CNN–AGRU Architectures for Encrypted Network Traffic Classification
}

\author{
    Venu Siddapura Govindaraju\textsuperscript{1}\orcidlink{0009-0000-7992-5708}
    \quad
    Rujjal Sada\textsuperscript{1}
    \quad
    Imadaldin Berika\textsuperscript{1}\orcidlink{0009-0002-4783-7687}
    \\[0.5em]
    \textit{\textsuperscript{1}University of Naples Federico II, Italy}
    \\[0.5em]
    \texttt{govindaraju.venu@outlook.com}
    \\
    \texttt{rujjal.sada@unina.it}
    \\
    \texttt{Imadaldin.mohamedberikaismail@unina.it}
}

\date{}

\begin{document}

\maketitle


\begin{abstract}
The increasing adoption of encryption protocols has made network traffic classification more challenging by limiting the effectiveness of traditional payload inspection techniques. Deep learning provides an alternative approach by learning discriminative patterns from available traffic representations without requiring the decryption of application content. This study presents a comparative evaluation of three deep learning architectures for encrypted network traffic classification: Convolutional Neural Networks (CNNs), CNN combined with Long Short-Term Memory (CNN--LSTM), and CNN combined with an Attention-based Gated Recurrent Unit (CNN--AGRU). The experiments use the USTC-TFC2016 dataset, considering two traffic representations: Flow+L7 and Session+L7. Application-layer payload bytes are extracted, standardized to 784 bytes through truncation or zero-padding, and transformed into $28 \times 28$ grayscale images for model training and evaluation. The classification tasks include binary classification of benign and malicious traffic and multi-class classification of individual application and malware categories. The results show that all three architectures achieve binary classification accuracy above 99.9\% across both traffic representations. For multi-class classification, CNN--AGRU achieves the highest reported accuracy, reaching 94.60\% with Flow+L7 and 91.34\% with Session+L7. These findings indicate the potential of combining convolutional feature extraction with attention-based recurrent modelling for multi-class encrypted traffic classification. However, further evaluation using independent datasets, controlled ablation experiments, and computational efficiency measurements is necessary to assess generalization and practical deployment suitability.
\end{abstract}


\section{Introduction}
\label{sec:introduction}
The continuous growth of networked applications and Internet services has substantially increased the volume and diversity of network traffic. Network traffic classification is consequently an important task in network management and cybersecurity, supporting application identification, traffic monitoring, quality-of-service management, and the detection of potentially malicious communication. However, the widespread adoption of encryption protocols has made conventional traffic classification increasingly challenging. In particular, encryption limits the availability of application-layer payload information, reducing the effectiveness of approaches that depend on payload inspection or predefined protocol signatures \cite{rezaei2019deep,okonkwo2022cnn}.

Traditional traffic classification techniques include port-based identification, deep packet inspection (DPI), and statistical flow analysis. Port-based methods rely on the association between applications and transport-layer port numbers, an assumption that is increasingly unreliable in environments where applications use dynamic ports, tunnelling, or shared communication infrastructure. DPI examines packet contents to identify application-specific information; however, its effectiveness is constrained when communication payloads are encrypted. These limitations have motivated the investigation of data-driven approaches that learn traffic patterns from available network representations \cite{rezaei2019deep}.

Machine learning and deep learning have emerged as promising approaches to this problem. Conventional machine learning methods typically depend on manually designed statistical features, whereas deep learning models can learn hierarchical representations directly from structured input data. Convolutional Neural Networks (CNNs), in particular, have been investigated for learning discriminative patterns from network traffic representations. Recurrent architectures, including Long Short-Term Memory (LSTM) networks and Gated Recurrent Units (GRUs), provide mechanisms for modelling sequential dependencies. Furthermore, attention mechanisms can assign different importance to elements of an input sequence, potentially improving the representation of relevant traffic patterns \cite{rezaei2019deep,liu2020attention,okonkwo2022cnn}.

Motivated by these developments, this study investigates a comparative deep learning framework for network traffic classification using three architectures: a Convolutional Neural Network (CNN), a hybrid CNN-LSTM model, and a hybrid CNN with an Attention-based Gated Recurrent Unit (CNN-AGRU). The experimental investigation is conducted using the USTC-TFC2016 traffic dataset, which contains benign and malware-related network traffic. The study considers two traffic representations, Flow+L7 and Session+L7, and transforms the corresponding extracted application-layer payload data into grayscale image representations for model input. The original selection comprises six benign application categories and six malware categories. However, Tinba produced no retained samples in the processed Flow+L7 and Session+L7 representations. Consequently, the effective multi-class classification task contains eleven categories. The models are evaluated on both binary classification, distinguishing benign from malware traffic, and multi-class classification, distinguishing individual traffic categories.

The central objective is to examine how convolutional feature extraction and recurrent sequence modelling affect classification performance under different traffic representations. In particular, the study investigates whether incorporating an attention-based recurrent component provides measurable benefits over CNN-only and CNN-LSTM architectures. The comparative evaluation considers multiple classification measures to provide a broader assessment of model performance rather than relying on accuracy alone.

The main contributions of this study are as follows:

\begin{itemize}
    \item A comparative evaluation of three deep learning architectures---CNN, CNN-LSTM, and CNN-AGRU---for network traffic classification.

    \item An empirical comparison of Flow+L7 and Session+L7 traffic representations to investigate the influence of traffic granularity on classification performance.

    \item An evaluation of both binary benign-versus-malware classification and multi-class traffic categorization using the selected USTC-TFC2016 traffic categories.

    \item An investigation of attention-based recurrent modelling in combination with convolutional feature extraction, with the aim of understanding its contribution to multi-class traffic classification performance.
\end{itemize}

The remainder of this paper is organized as follows. Section~\ref{sec:related_work} reviews existing research on encrypted network traffic classification and deep learning-based approaches. Section~\ref{sec:dataset} describes the dataset and classification tasks. Section~\ref{sec:preprocessing} presents the preprocessing pipeline and traffic representations. Section~\ref{sec:methodology} describes the evaluated deep learning architectures. Section~\ref{sec:results} presents and discusses the experimental results, while Section~\ref{sec:limitations} discusses the limitations and threats to validity. Finally, Section~\ref{sec:conclusion} concludes the study and outlines directions for future work.

\section{Related Work}
\label{sec:related_work}

\subsection{Traditional and Flow-Based Traffic Classification}

Network traffic classification has traditionally relied on port-based identification, protocol analysis, statistical traffic characteristics, and Deep Packet Inspection (DPI). Port-based methods identify network services through predefined transport-layer port numbers. However, their effectiveness is limited when applications use dynamic or non-standard ports, tunnelling, or other communication configurations. DPI provides a more detailed approach by examining packet contents to identify application-specific information. Nevertheless, its effectiveness is constrained when communication payloads are encrypted \cite{rezaei2019deep,velan2015survey}.

To address the limitations of port-based identification and payload inspection, researchers have investigated statistical and flow-based classification methods. These approaches analyse observable traffic characteristics, such as packet sizes, packet counts, flow duration, and inter-arrival times, rather than relying exclusively on application payloads. Roughan et al. investigated statistical signature-based traffic classification for quality-of-service mapping, demonstrating the use of traffic measurements to distinguish different classes of network traffic \cite{roughan2004class}. Moore and Zuev explored Bayesian analysis techniques for Internet traffic classification, providing another example of statistical approaches to traffic identification \cite{moore2005bayesian}.

Machine learning-based traffic classification has also been extensively reviewed by Nguyen and Armitage, who discussed different classification techniques and their application to Internet traffic \cite{nguyen2008survey}. Velan et al. subsequently reviewed methods for encrypted traffic classification and analysis, highlighting the challenges associated with identifying network applications when payload information is unavailable or protected \cite{velan2015survey}.

The use of temporal traffic characteristics has also been investigated for encrypted communication. Draper-Gil et al. studied the characterization of encrypted and VPN traffic using time-related features, illustrating the relevance of temporal information for distinguishing encrypted traffic categories \cite{drapergil2016encrypted}. Rezaei and Liu further reviewed deep learning approaches for encrypted traffic classification and discussed the limitations of conventional methods in increasingly encrypted network environments \cite{rezaei2019deep}.

More recent surveys have examined the development of encrypted traffic identification and classification techniques, including their challenges and future research directions \cite{sharma2025survey,dong2025pretraining}. These studies indicate the continuing importance of developing classification approaches that can learn useful traffic representations without depending entirely on conventional payload inspection.

\subsection{Machine Learning and Deep Learning Approaches}

Machine learning approaches commonly formulate network traffic classification as a supervised learning problem in which extracted traffic features are used to predict application or security categories. Conventional classifiers can provide effective decision boundaries for structured traffic features, but their performance depends on the quality of feature extraction and selection. Nguyen and Armitage provide an overview of machine learning techniques for Internet traffic classification, discussing their methods and practical requirements \cite{nguyen2008survey}.

Deep learning approaches provide an alternative by learning hierarchical representations directly from input data. Convolutional Neural Networks (CNNs), in particular, can learn local patterns from structured representations. Their underlying feature-learning principles are supported by foundational work on convolutional neural networks and deep learning \cite{lecun1998gradient,goodfellow2016deeplearning}.

Wang et al. proposed a CNN-based method for malware traffic classification by transforming traffic data into image representations, allowing the model to learn discriminative patterns directly from the input \cite{wang2017malware}. Okonkwo et al. also presented a CNN-based approach to encrypted network traffic classification, demonstrating the application of convolutional learning to traffic identification \cite{okonkwo2022cnn}.

Image-based representations have also been explored through the FlowPic approach. Shapira and Shavitt introduced FlowPic, which transforms network-flow information into image representations and applies image-classification techniques to encrypted traffic identification \cite{shapira2019flowpic}. Their subsequent work investigated FlowPic as a generic representation for encrypted traffic classification and application identification \cite{shapira2021flowpic}. These studies provide a relevant foundation for representing network traffic in image form and motivate the use of CNN-based feature extraction.

Other studies have explored deep learning for encrypted mobile traffic. Aceto et al. investigated deep learning techniques for mobile encrypted traffic classification, discussing experimental evaluation, design considerations, and challenges associated with these approaches \cite{aceto2019mobile}. Their work also investigated multimodal deep learning for mobile encrypted traffic classification through the MIMETIC approach \cite{aceto2019mimetic}. Lotfollahi et al. proposed Deep Packet, a deep-learning-based approach for encrypted traffic classification, further demonstrating the application of learned representations to this problem \cite{lotfollahi2020deeppacket}.

Recent research reviews have also considered the development of deep learning and pre-training techniques for encrypted traffic classification, indicating the continued interest in representation learning and more advanced learning strategies for traffic analysis \cite{dong2025pretraining,sharma2025survey}.

\subsection{Recurrent and Hybrid Deep Learning Architectures}

Network traffic may contain sequential patterns that are not fully represented by considering individual observations independently. Recurrent Neural Networks (RNNs) and their variants are designed to model dependencies across ordered sequences. The RNN encoder--decoder framework introduced by Cho et al. provides an influential formulation for learning sequential representations \cite{cho2014rnn}. Long Short-Term Memory (LSTM) networks introduce gating mechanisms to regulate information flow and support the learning of longer-range dependencies \cite{hochreiter1997lstm}.

Hybrid CNN--LSTM architectures combine convolutional feature extraction with recurrent sequence modelling. In this configuration, convolutional layers learn local patterns from the input representation, while recurrent layers process the resulting feature sequences. Related network traffic classification research has investigated combinations of convolutional and recurrent neural networks, including architectures for Internet of Things traffic classification \cite{lopezmartin2017network}.

These hybrid architectures provide a framework for combining spatial feature extraction and sequential modelling. However, the addition of recurrent components also introduces further model parameters and computational operations. Their effectiveness therefore needs to be assessed in relation to the input representation, model configuration, and characteristics of the classification task. A comparative evaluation against a CNN baseline can help determine whether the additional sequence-modelling component provides measurable benefits.

\subsection{Attention-Based Recurrent Models}

Attention mechanisms provide a means of assigning different importance weights to elements of an input sequence or intermediate representation. The attention-based sequence-learning approach introduced by Bahdanau et al. established a mechanism for dynamically weighting relevant parts of an input sequence during prediction \cite{bahdanau2015attention}. In recurrent models, this principle can allow a model to emphasize informative portions of a sequence rather than treating all time steps as equally relevant.

Liu et al. proposed an attention-based bidirectional Gated Recurrent Unit (GRU) architecture for HTTPS traffic classification \cite{liu2020attention}. Their approach combines bidirectional recurrent processing with an attention mechanism to identify informative features in encrypted HTTPS communication. This study demonstrates the relevance of attention-based recurrent architectures to encrypted application traffic classification.

Related work has also investigated attention mechanisms in other traffic-analysis settings. Feng et al. introduced a Gated Recurrent Graph Convolutional Attention Network for traffic-flow prediction, combining recurrent temporal modelling with attention-based feature weighting and graph-based spatial representation \cite{feng2023grgcan}. Although their task concerns traffic-flow prediction rather than encrypted computer-network traffic classification, it illustrates the broader application of attention-based recurrent and graph-learning techniques to traffic-related information.

More recent reviews of encrypted traffic classification also identify deep learning, representation learning, and pre-training as important directions in the development of traffic analysis methods \cite{dong2025pretraining,sharma2025survey}.

Building on the relevance of recurrent and attention-based methods, the present study evaluates a CNN combined with an Attention-based Gated Recurrent Unit (CNN--AGRU). The architecture combines convolutional feature extraction with recurrent processing and attention, as described in the methodology section.

\subsection{Research Gap and Positioning of This Study}

The literature discussed above illustrates the use of different machine learning and deep learning architectures for network traffic analysis. Traditional statistical and flow-based approaches use observable traffic characteristics, while CNN-based methods provide a mechanism for learning local patterns from structured traffic representations. Recurrent architectures, including LSTM and GRU, can model sequential dependencies, while attention-based recurrent approaches provide a mechanism for assigning different importance to elements of a sequence \cite{nguyen2008survey,shapira2021flowpic,lopezmartin2017network,liu2020attention}.

However, the performance of these architectures needs to be examined in relation to the traffic representation and classification task. In particular, comparing different traffic aggregation levels can help investigate whether the representation of network traffic influences classification performance. Similarly, evaluating recurrent and attention-based components against a CNN baseline can provide insight into their contribution to the classification task.

Accordingly, this study compares three deep learning configurations: CNN, CNN--LSTM, and CNN--AGRU. The evaluation considers binary classification, distinguishing benign from malware traffic, and multi-class classification of individual traffic categories. It also examines two traffic representations, Flow+L7 and Session+L7, to investigate how traffic representation and model architecture relate to classification performance.

Rather than proposing a new general-purpose recurrent architecture, this work focuses on the comparative evaluation of these three configurations within the selected USTC-TFC2016 encrypted-traffic classification setting. The experimental methodology and evaluation results are presented in the subsequent sections.

\section{Dataset and Problem Formulation}
\label{sec:dataset}

\subsection{USTC-TFC2016 Dataset}
\label{subsec:ustc_dataset}

This study uses the USTC-TFC2016 dataset, a publicly available network traffic dataset containing benign application traffic and malicious traffic associated with different malware families. The dataset is distributed in Packet Capture (PCAP) format and provides labelled traffic samples for network traffic classification.

The dataset used in this study was obtained through a publicly available Kaggle distribution of USTC-TFC2016. To manage preprocessing requirements while retaining a range of traffic behaviours, the study selected six benign categories and six malicious categories from the original collection.

The selected benign categories are BitTorrent, FaceTime, Gmail, Outlook, Skype, and World of Warcraft. The selected malicious categories are Zeus, Shifu, HtBot, Tinba, Nsis-ay, and Miuref.

The dataset supports two classification tasks. The first is binary classification, which distinguishes benign traffic from malicious traffic. The second is multi-class classification, which identifies the application or malware category associated with a traffic sample.

\subsection{Traffic Categories}
\label{subsec:traffic_categories}

Table~\ref{tab:traffic_categories} summarizes the traffic categories initially selected for this study.

\begin{table}[htbp]
\centering
\caption{Benign and malicious traffic categories selected from USTC-TFC2016.}
\label{tab:traffic_categories}
\begin{tabular}{ll}
\hline
\textbf{Benign categories} & \textbf{Malicious categories} \\
\hline
BitTorrent          & Zeus \\
FaceTime            & Shifu \\
Gmail               & HtBot \\
Outlook             & Tinba \\
Skype               & Nsis-ay \\
World of Warcraft   & Miuref \\
\hline
\end{tabular}
\end{table}

Although six categories were initially selected for each group, the preprocessing results show that no application-layer traffic was retained for Tinba. Specifically, the traffic-splitting stage generated zero Flow+L7 flows and zero Session+L7 sessions for this category. Consequently, Tinba does not contribute samples to the two L7 representations used for model training.

The effective multi-class classification task therefore contains eleven represented categories: six benign application categories and five malicious categories. This distinction is important when interpreting the multi-class classification results.

\subsection{Traffic Granularity and Representation}
\label{subsec:traffic_representation}

Network traffic can be represented at different levels of granularity. This study considers flow-based and session-based representations.

A network flow is defined using the five-tuple consisting of the source IP address, source port, destination IP address, destination port, and transport protocol. Packets sharing the same five-tuple are grouped into a flow and considered in transmission order.

A session represents bidirectional communication between two endpoints. It combines traffic travelling in both directions, thereby providing a broader representation of the communication between the endpoints.

Let the raw traffic be represented as a set of packets:

\begin{equation}
P = \{p_1,p_2,\ldots,p_n\},
\end{equation}

where each packet is represented by:

\begin{equation}
p_i = (x_i,b_i,t_i),
\end{equation}

where $x_i$ denotes the five-tuple identifier, $b_i$ represents the packet size in bytes, and $t_i$ denotes the packet transmission time.

Based on these packet characteristics, packets are grouped into flows or sessions before being transformed into the representations used by the classification models.

\subsection{Layer-Based Traffic Representation}
\label{subsec:layer_representation}

The study initially considered traffic representations containing information from all packet layers and representations restricted to the application layer. The four considered configurations were:

\begin{itemize}
    \item \textbf{Flow+All:} Flow-based traffic retaining packet headers and payloads.

    \item \textbf{Flow+L7:} Flow-based traffic represented using application-layer payload data.

    \item \textbf{Session+All:} Session-based traffic retaining packet headers and payloads.

    \item \textbf{Session+L7:} Session-based traffic represented using application-layer payload data.
\end{itemize}

For the subsequent image-generation and model-training stages, the study selected Flow+L7 and Session+L7. In these representations, only application-layer payloads are extracted, excluding lower-layer information such as IP and transport-layer headers from the L7 input.

The selected configurations allow the investigation of two different traffic aggregation levels while maintaining a consistent application-layer representation.

\subsection{Dataset Statistics}
\label{subsec:dataset_statistics}

The traffic-splitting stage generated the flow and session samples summarized in Tables~\ref{tab:benign_traffic_counts} and~\ref{tab:malware_traffic_counts}. The tables distinguish between the ALL representations, which retain packet headers and payloads, and the L7 representations, which contain application-layer payload data.

\begin{table}[htbp]
\centering
\caption{Benign traffic samples generated during traffic splitting.}
\label{tab:benign_traffic_counts}
\small
\begin{tabular}{lrrrr}
\hline
\textbf{Application} &
\textbf{Flows (ALL)} &
\textbf{Sessions (ALL)} &
\textbf{Flow+L7} &
\textbf{Session+L7} \\
\hline
BitTorrent          & 15,000 & 7,517 & 7,502  & 7,502 \\
FaceTime            & 6,000  & 6,000 & 6,000  & 6,000 \\
Gmail               & 17,178 & 8,629 & 6,828  & 6,442 \\
Outlook             & 14,984 & 7,524 & 7,475  & 7,475 \\
Skype               & 12,000 & 6,321 & 6,089  & 6,089 \\
World of Warcraft   & 15,761 & 7,883 & 15,679 & 7,853 \\
\hline
Total               & 80,923 & 43,874 & 49,573 & 41,361 \\
\hline
\end{tabular}
\end{table}

\begin{table}[htbp]
\centering
\caption{Malicious traffic samples generated during traffic splitting.}
\label{tab:malware_traffic_counts}
\small
\begin{tabular}{lrrrr}
\hline
\textbf{Malware} &
\textbf{Flows (ALL)} &
\textbf{Sessions (ALL)} &
\textbf{Flow+L7} &
\textbf{Session+L7} \\
\hline
HtBot   & 12,624 & 6,339  & 8,958  & 4,672 \\
Miuref  & 20,752 & 13,478 & 9,799  & 4,900 \\
Nsis-ay & 11,014 & 6,069  & 10,919 & 6,013 \\
Shifu   & 15,763 & 9,631  & 718    & 359 \\
Tinba   & 16,207 & 8,503  & 0      & 0 \\
Zeus    & 21,741 & 10,970 & 978    & 499 \\
\hline
Total   & 98,101 & 54,990 & 31,372 & 16,443 \\
\hline
\end{tabular}
\end{table}

For the selected representations, the total numbers of traffic units generated during traffic splitting were 80,945 for Flow+L7 and 57,804 for Session+L7. These totals consist of both benign and malicious traffic samples and are calculated before subsequent cleaning and image conversion.

\subsection{Problem Formulation}
\label{subsec:problem_formulation}

The classification problem is formulated as a supervised learning task. Each processed traffic sample is associated with a ground-truth label, and a deep learning model learns a mapping from its input representation to the corresponding traffic category.

Let the dataset be represented as:

\begin{equation}
\mathcal{D} = \{(X_i,y_i)\}_{i=1}^{N},
\end{equation}

where $X_i$ denotes the input representation of the $i$-th traffic sample, $y_i$ denotes its corresponding label, and $N$ represents the total number of samples in the dataset.

The study investigates two classification settings.

\paragraph{Binary classification.}

Binary classification distinguishes benign traffic from malicious traffic. The label is defined as:

\begin{equation}
y_i^{(bin)} \in \{0,1\},
\end{equation}

where label $0$ represents benign traffic and label $1$ represents malicious traffic.

The model learns a function:

\begin{equation}
f_{\theta}^{(bin)}(X_i)
=
\hat{y}_i^{(bin)},
\end{equation}

where $\theta$ represents the trainable model parameters and $\hat{y}_i^{(bin)}$ denotes the predicted binary class.

\paragraph{Multi-class classification.}

Multi-class classification identifies the specific application or malware category associated with a traffic sample. For the selected L7 representations, the effective number of represented categories is eleven.

The corresponding label is defined as:

\begin{equation}
y_i^{(multi)} \in \{0,1,\ldots,10\}.
\end{equation}

The multi-class model learns a mapping:

\begin{equation}
f_{\theta}^{(multi)}(X_i)
=
\hat{y}_i^{(multi)},
\end{equation}

where the predicted output identifies one of the represented traffic categories.

\subsection{Classification Objectives}
\label{subsec:classification_objectives}

The experimental evaluation compares three deep learning configurations: CNN, CNN--LSTM, and CNN--AGRU. Each architecture is evaluated for binary and multi-class classification using both Flow+L7 and Session+L7 input representations.

The objective is to investigate how the choice of neural architecture and traffic representation affects classification performance. The experimental design therefore considers the following dimensions:

\begin{itemize}
    \item \textbf{Classification task:} Binary and multi-class classification.

    \item \textbf{Traffic granularity:} Flow-based and session-based representations.

    \item \textbf{Deep learning architecture:} CNN, CNN--LSTM, and CNN--AGRU.
\end{itemize}

The detailed preprocessing pipeline, model architectures, training configuration, and evaluation methodology are presented in the following sections.

\section{Data Preprocessing and Traffic Representation}
\label{sec:preprocessing}

\subsection{Overview of the Preprocessing Pipeline}
\label{subsec:preprocessing_overview}

The raw USTC-TFC2016 dataset is distributed in PCAP format and contains packet-level network traffic. Since the selected deep learning architectures operate on structured numerical inputs, preprocessing is required to transform the original packet captures into a consistent representation.

The preprocessing pipeline consists of traffic splitting, traffic cleaning, image generation, dataset partitioning, and conversion into the IDX format. Two traffic representations are considered throughout the subsequent experiments: Flow+L7 and Session+L7.

The overall procedure can be summarized as follows:

\begin{enumerate}
    \item Extract packet information from the original PCAP files.
    \item Group packets into unidirectional flows or bidirectional sessions.
    \item Extract application-layer payload data for the L7 representations.
    \item Remove empty and duplicate traffic samples.
    \item Standardize the payload length and convert each sample into a grayscale image.
    \item Divide the generated images into training, validation, and test sets.
    \item Convert the resulting images and labels into IDX files.
\end{enumerate}

\subsection{Traffic Splitting}
\label{subsec:traffic_splitting}

Traffic splitting transforms continuous packet captures into individual traffic units suitable for classification. The process begins by extracting packet-level information, including source and destination IP addresses, source and destination ports, and the transport protocol.

For flow-based representation, packets are grouped according to their five-tuple:

\begin{equation}
K_{\mathrm{flow}} =
(\mathrm{srcIP},\mathrm{srcPort},
\mathrm{dstIP},\mathrm{dstPort},\mathrm{protocol}).
\end{equation}

Packets sharing the same five-tuple are assigned to the corresponding flow and arranged in transmission order.

For session-based representation, packets travelling in opposite directions between two endpoints are grouped into a bidirectional communication unit. This provides a representation of both outgoing and incoming traffic within the same session.

Following traffic grouping, the data is stored according to the selected representation. Flow+All and Session+All retain packet headers and payloads in PCAP format. In contrast, Flow+L7 and Session+L7 extract application-layer payload data and store the resulting traffic units in binary files.

\subsection{Traffic Cleaning and Anonymization}
\label{subsec:traffic_cleaning}

After traffic splitting, a cleaning stage is applied to remove redundant or unsuitable traffic samples.

The cleaning procedure includes the following operations:

\begin{itemize}
    \item \textbf{IP address anonymization:} Source and destination IP addresses can be randomized to remove identifying information.

    \item \textbf{MAC address anonymization:} MAC addresses can also be randomized to reduce the influence of identifying information from the data-link layer.

    \item \textbf{Empty sample removal:} Flows and sessions without application-layer payload data are removed, particularly for L7 representations.

    \item \textbf{Duplicate removal:} Identical traffic files are detected using SHA-256 hash comparisons, and duplicate samples are removed.
\end{itemize}

The thesis notes that IP and MAC anonymization was optional and was not applied when all traffic originated from the same network. Therefore, anonymization should not be interpreted as having been applied uniformly to every sample.

The resulting cleaned traffic units are used in the subsequent image-generation stage.

\subsection{Application-Layer Payload Representation}
\label{subsec:payload_representation}

The selected Flow+L7 and Session+L7 representations retain application-layer payload data while excluding lower-layer packet headers from the image-generation input.

For each processed traffic unit, the extracted application-layer data is stored as a binary sequence. Let the payload associated with a traffic unit be represented as:

\begin{equation}
B_i = (b_1,b_2,\ldots,b_{L_i}),
\end{equation}

where $b_j$ denotes a byte value and $L_i$ is the original payload length.

Since the lengths of network flows and sessions can vary, a fixed-size representation is required before image generation. In this study, each payload is standardized to 784 bytes. Payloads longer than 784 bytes are truncated, whereas shorter payloads are padded with zero-valued bytes.

The resulting standardized representation is:

\begin{equation}
\widetilde{B}_i =
\begin{cases}
(b_1,\ldots,b_{784}), & L_i \geq 784,\\
(b_1,\ldots,b_{L_i},0,\ldots,0), & L_i < 784.
\end{cases}
\end{equation}

This operation produces a fixed-length input for every retained traffic sample.

\subsection{Grayscale Image Generation}
\label{subsec:image_generation}

After payload-length standardization, each sequence of 784 bytes is transformed into a two-dimensional grayscale image.

Each byte value is directly mapped to a pixel intensity in the range from 0 to 255. The resulting sequence is reshaped into a $28 \times 28$ matrix:

\begin{equation}
I_i = \operatorname{reshape}(\widetilde{B}_i,28,28).
\end{equation}

The generated image can be represented as:

\begin{equation}
I_i \in \{0,1,\ldots,255\}^{28 \times 28}.
\end{equation}

Consequently, each traffic flow or session is represented by a grayscale image containing 784 pixel values. The generated images are saved in PNG format and subsequently used as inputs to the deep learning architectures.

This representation allows convolutional layers to learn spatial patterns from the byte-derived image structure. It also provides a common input format for comparing the CNN, CNN--LSTM, and CNN--AGRU configurations.

\subsection{Image Dataset Composition}
\label{subsec:image_dataset_composition}

Following image generation and cleaning, the thesis reports the image counts shown in Table~\ref{tab:image_counts}.

\begin{table}[htbp]
\centering
\caption{Generated grayscale image counts for the selected traffic representations.}
\label{tab:image_counts}
\begin{tabular}{lrrr}
\hline
\textbf{Representation} & \textbf{Benign} & \textbf{Malware} & \textbf{Total} \\
\hline
Flow+L7    & 40,156 & 28,433 & 68,589 \\
Session+L7 & 39,769 & 16,060 & 55,829 \\
\hline
Total      & 79,925 & 44,493 & 124,418 \\
\hline
\end{tabular}
\end{table}

The class-level image counts indicate that the dataset is not uniformly distributed across traffic categories. In particular, some malware categories contribute substantially fewer images than the larger benign and malware categories. This imbalance is relevant when interpreting classification performance, especially for metrics that account for individual class performance.

\subsection{Dataset Partitioning}
\label{subsec:dataset_partitioning}

The generated images are divided into training, validation, and test subsets before conversion into IDX format. According to the thesis, the intended partition proportions are:

\begin{itemize}
    \item \textbf{Training set (70\%):} Used to optimize the model parameters.
    \item \textbf{Validation set (20\%):} Used for model monitoring and hyperparameter selection.
    \item \textbf{Test set (10\%):} Reserved for final model evaluation.
\end{itemize}

The thesis reports the following image distribution after splitting:

\begin{table}[htbp]
\centering
\caption{Reported image distribution across training, validation, and test subsets.}
\label{tab:dataset_split}
\begin{tabular}{lrrr}
\hline
\textbf{Representation} & \textbf{Training} & \textbf{Validation} & \textbf{Test} \\
\hline
Flow+L7 (Benign)    & 28,407 & 8,030 & 4,020 \\
Flow+L7 (Malware)   & 23,100 & 6,518 & 3,248 \\
Session+L7 (Benign) & 27,836 & 7,952 & 3,981 \\
Session+L7 (Malware)& 13,240 & 3,700 & 1,849 \\
\hline
Total               & 92,583 & 26,200 & 13,098 \\
\hline
\end{tabular}
\end{table}

The reported split counts do not reconcile with the image-generation totals in Table~\ref{tab:image_counts}. The image-generation tables report 124,418 images, whereas the partition table reports 131,881 samples, resulting in a difference of 7,463 samples. This discrepancy is retained here as reported in the thesis and requires verification against the original preprocessing outputs.

The training, validation, and test subsets are intended to serve separate purposes. The training subset is used to optimize model parameters, the validation subset supports model monitoring and hyperparameter selection, and the test subset is reserved for final evaluation.

\subsection{IDX Dataset Conversion}
\label{subsec:idx_conversion}

Following dataset partitioning, the generated PNG images are loaded and converted into numerical arrays using NumPy. The image arrays and their corresponding labels are then stored in the IDX binary format.

The conversion procedure consists of the following steps:

\begin{enumerate}
    \item Load the grayscale PNG images and convert them into numerical arrays.
    \item Represent pixel values in the range from 0 to 255 during IDX conversion.
    \item Assign binary labels, where 0 represents benign traffic and 1 represents malware traffic.
    \item Assign multi-class labels corresponding to the application or malware category.
    \item Store image data and labels in separate IDX files for each dataset partition.
\end{enumerate}

Separate files are generated for training, validation, and test data. Each partition contains an image file, a binary-label file, and a multi-class-label file.

The resulting IDX datasets provide a consistent input format for the three evaluated architectures. Both binary and multi-class experiments use the same underlying image representations, with the corresponding label files selected according to the classification task.

\subsection{Summary}
\label{subsec:preprocessing_summary}

The preprocessing pipeline transforms raw packet captures into fixed-size grayscale images representing individual network flows or bidirectional sessions. The use of Flow+L7 and Session+L7 allows the study to compare two traffic aggregation levels while retaining application-layer payload information.

The resulting image datasets are used as common inputs for the CNN, CNN--LSTM, and CNN--AGRU architectures. The following section describes the architectures and their respective components.

\section{Proposed Methodology}
\label{sec:methodology}

This study investigates deep learning architectures for encrypted network traffic classification using image-based traffic representations. The proposed methodology comprises traffic extraction, preprocessing, image construction, feature learning, and classification. Three architectures are investigated: a Convolutional Neural Network (CNN), a CNN combined with Long Short-Term Memory (CNN--LSTM), and a CNN combined with an attention-based Gated Recurrent Unit (CNN--AGRU).

The objective is to investigate how spatial feature extraction and recurrent representation learning contribute to the classification of benign and malicious network traffic. In particular, the attention-based recurrent architecture is evaluated to examine whether assigning different importance to intermediate representations improves multiclass classification performance.

\subsection{Overview of the Classification Pipeline}
\label{subsec:pipeline}

The proposed approach transforms raw network traffic into structured image representations that can be processed by deep learning models. The methodology consists of the following stages:

\begin{enumerate}
    \item \textbf{Traffic extraction:} Raw PCAP files are processed to identify individual unidirectional flows and bidirectional sessions.

    \item \textbf{Application-layer extraction:} Layer 7 payload bytes are extracted from the corresponding traffic units. The experiments consider Flow+L7 and Session+L7 representations.

    \item \textbf{Traffic preprocessing:} Empty traffic units and duplicate files are removed. Payloads are standardized to a fixed length.

    \item \textbf{Image construction:} The standardized byte sequences are mapped to grayscale pixel values and reshaped into $28 \times 28$ images.

    \item \textbf{Model learning:} CNN, CNN--LSTM, and CNN--AGRU architectures learn representations from the generated traffic images.

    \item \textbf{Classification:} The learned representations are used for binary classification (benign or malware) and multiclass classification (individual application and malware categories).
\end{enumerate}

The resulting pipeline provides a common input representation for comparing the three architectures under the same traffic representation settings.

\subsection{Traffic Representation and Image Construction}
\label{subsec:traffic-image}

Network traffic is represented at two levels of granularity: flow and session. A flow is defined using the five-tuple consisting of source IP address, source port, destination IP address, destination port, and transport protocol. It represents unidirectional communication. A session combines traffic in both directions between two communicating endpoints.

For each traffic unit, only the application-layer payload bytes are retained in the L7 representation. This approach enables the models to learn patterns from the available payload-byte sequences without requiring the decryption of encrypted application data.

Since traffic units may contain different amounts of data, each extracted payload is standardized to 784 bytes. Payloads longer than this limit are truncated, while shorter payloads are padded with zero-valued bytes. Each byte value is mapped directly to a grayscale intensity in the range $[0,255]$.

Let the standardized byte sequence be denoted by
$\widetilde{B}=(b_0,b_1,\ldots,b_{783})$. The resulting sequence is reshaped into a two-dimensional grayscale image:

\begin{equation}
I \in \{0,1,\ldots,255\}^{28 \times 28}.
\end{equation}

The transformation can be expressed as:

\begin{equation}
I(i,j) = b_{28i+j},
\end{equation}

where $i,j \in \{0,\ldots,27\}$ represent the image coordinates.

This transformation provides a uniform input representation for the convolutional architectures while preserving the order of bytes within the standardized sequence.

\subsection{Convolutional Neural Network}
\label{subsec:cnn}

A Convolutional Neural Network (CNN) is used as the baseline architecture for extracting spatial features from the grayscale traffic images. CNNs apply learnable convolutional filters to local regions of an input image, enabling the extraction of hierarchical patterns without requiring manual feature engineering.

The input to the network is a $28 \times 28$ grayscale image. The convolutional layers use $3 \times 3$ kernels to extract local spatial features. Each convolutional operation is followed by a Rectified Linear Unit (ReLU) activation:

\begin{equation}
f(x)=\max(0,x).
\end{equation}

For an input feature map $X$ and a convolutional kernel $W$, the convolution operation can be expressed as:

\begin{equation}
Y(i,j)=
\sum_{m=0}^{M-1}
\sum_{n=0}^{N-1}
X(i+m,j+n)W(m,n),
\end{equation}

where $Y(i,j)$ denotes the resulting feature-map value and $M$ and $N$ represent the kernel dimensions.

Max-pooling operations reduce the spatial dimensions of the feature maps while retaining the strongest activations. The resulting feature maps are flattened and passed through fully connected layers to obtain the final classification representation.

The output layer depends on the classification task. For binary classification, the network uses one output neuron with a sigmoid activation function to distinguish between benign and malicious traffic. For multiclass classification, the output layer contains eleven neurons corresponding to the six benign application categories and five malware families, with softmax activation to obtain class probabilities.

\begin{figure}[t]
    \centering
    \includegraphics[width=0.75\linewidth]{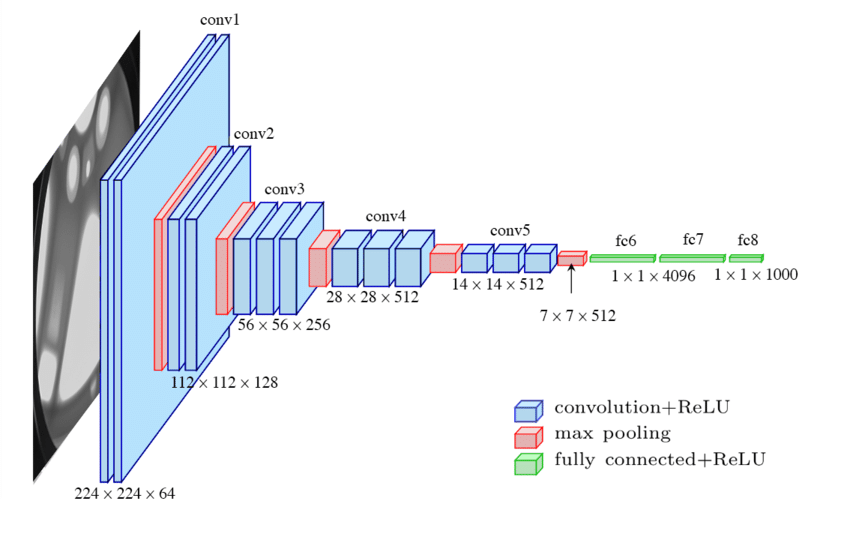}
    \caption{Illustration of a convolutional neural network consisting of convolutional, max-pooling, and fully connected layers. This diagram illustrates the general CNN processing structure rather than the exact layer configuration used in the experiments.}
    \label{fig:cnn-architecture}
\end{figure}

Figure~\ref{fig:cnn-architecture} illustrates the general structure of a CNN, including its convolutional, pooling, and fully connected components.

The CNN architecture provides the baseline against which the recurrent extensions are evaluated.

\subsection{CNN--LSTM Architecture}
\label{subsec:cnn-lstm}

Although CNNs are effective at extracting spatial features, they do not explicitly model sequential dependencies. To investigate the contribution of recurrent learning, a Long Short-Term Memory (LSTM) network is integrated with the CNN feature extractor.

LSTM networks are a type of recurrent neural network designed to retain information over multiple time steps. They employ a cell state and three gating mechanisms: the forget gate, input gate, and output gate. These gates regulate the information retained, updated, and propagated through the recurrent network \cite{understandlstm}.

The forget gate determines which information from the previous cell state should be retained:

\begin{equation}
f_t =
\sigma\left(
W_f [h_{t-1},x_t]+b_f
\right).
\end{equation}

The input gate determines which new information should be incorporated:

\begin{equation}
i_t =
\sigma\left(
W_i [h_{t-1},x_t]+b_i
\right).
\end{equation}

The candidate cell-state representation is computed as:

\begin{equation}
\widetilde{C}_t =
\tanh\left(
W_C [h_{t-1},x_t]+b_C
\right).
\end{equation}

The cell state is then updated according to:

\begin{equation}
C_t =
f_t \odot C_{t-1}
+
i_t \odot \widetilde{C}_t.
\end{equation}

Finally, the output gate determines the hidden-state representation:

\begin{equation}
o_t =
\sigma\left(
W_o [h_{t-1},x_t]+b_o
\right),
\end{equation}

\begin{equation}
h_t =
o_t \odot \tanh(C_t).
\end{equation}

Here, $x_t$ denotes the input at time step $t$, $h_{t-1}$ represents the previous hidden state, $C_{t-1}$ is the previous cell state, $\sigma$ is the sigmoid activation function, and $\odot$ denotes element-wise multiplication.

In the CNN--LSTM architecture, the CNN feature extractor consists of two convolutional layers with 32 and 64 filters, respectively. Both layers use $3 \times 3$ kernels and ReLU activation, followed by $2 \times 2$ max-pooling operations. A dropout layer with a rate of 0.3 is applied after the convolutional feature extraction.

The resulting feature maps are reshaped into a sequence suitable for recurrent processing. An LSTM layer with 64 units processes the sequence and produces the final recurrent representation. A further dropout layer with a rate of 0.3 is applied before the classification output.

The output layer uses one sigmoid neuron for binary classification or eleven softmax neurons for multiclass classification. This architecture combines spatial feature extraction with recurrent sequence modelling.

\begin{figure}[t]
    \centering
    \includegraphics[width=0.75\linewidth]{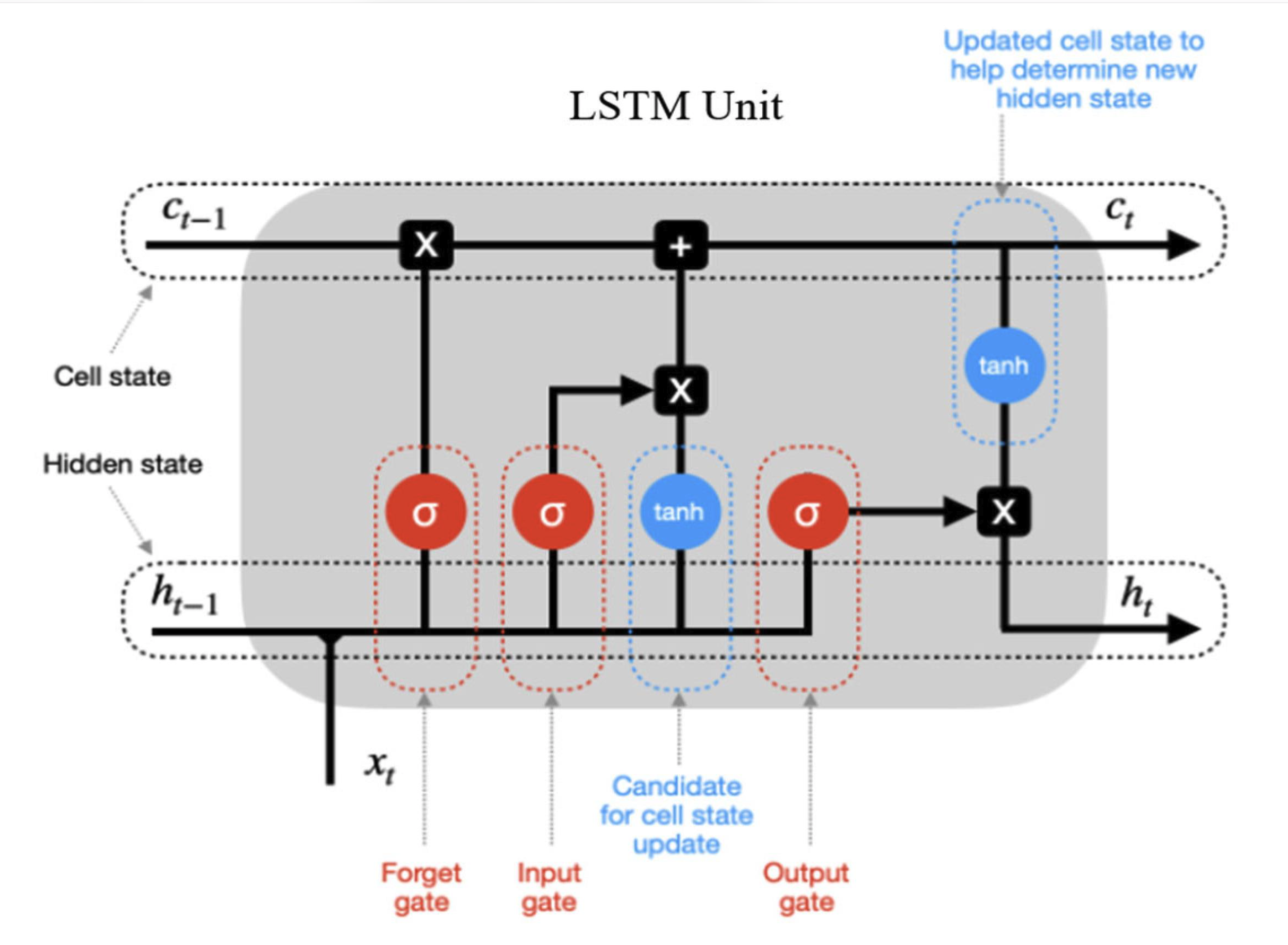}
    \caption{Internal structure of an LSTM recurrent unit, illustrating the forget, input, and output gates and the cell-state update mechanism.}
    \label{fig:lstm-cell}
\end{figure}

Figure~\ref{fig:lstm-cell} illustrates the internal structure of an LSTM recurrent unit.

\subsection{CNN--AGRU Architecture}
\label{subsec:cnn-agru}

The third architecture combines convolutional feature extraction with an attention-based Gated Recurrent Unit (AGRU). The purpose of this architecture is to incorporate recurrent feature learning with an attention mechanism that assigns different importance to the hidden representations produced at different time steps.

A standard Gated Recurrent Unit (GRU) uses two gating mechanisms: a reset gate and an update gate. Compared with LSTM, GRU combines the information-control mechanisms into a simpler recurrent structure.

The reset gate controls the contribution of the previous hidden state when computing the candidate representation:

\begin{equation}
r_t =
\sigma\left(
W_r[h_{t-1},x_t]+b_r
\right).
\end{equation}

The update gate determines the contribution of the previous hidden state and the candidate hidden state:

\begin{equation}
z_t =
\sigma\left(
W_z[h_{t-1},x_t]+b_z
\right).
\end{equation}

The candidate hidden state is calculated as:

\begin{equation}
\widetilde{h}_t =
\tanh\left(
W_h[r_t \odot h_{t-1},x_t]+b_h
\right).
\end{equation}

The final hidden state is obtained as:

\begin{equation}
h_t =
(1-z_t)\odot h_{t-1}
+
z_t\odot\widetilde{h}_t.
\end{equation}

Here, $r_t$ and $z_t$ denote the reset and update gates, respectively. $W_r$, $W_z$, and $W_h$ are learnable weight matrices, while $b_r$, $b_z$, and $b_h$ are the corresponding bias terms.

\begin{figure}[t]
    \centering
    \includegraphics[width=0.75\linewidth]{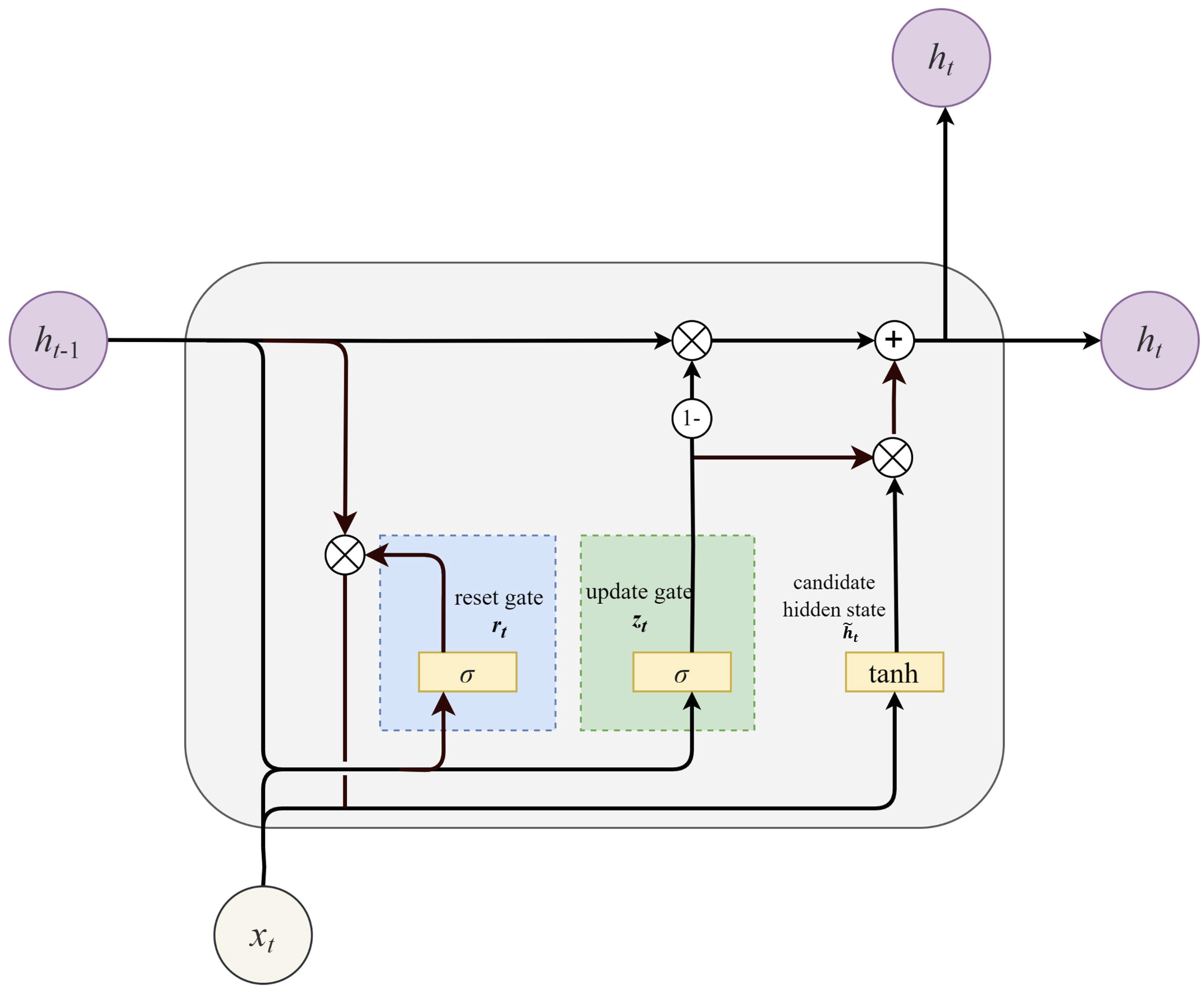}
    \caption{Internal structure of a standard Gated Recurrent Unit (GRU), illustrating the reset and update gates.}
    \label{fig:gru-cell}
\end{figure}

Figure~\ref{fig:gru-cell} illustrates the internal structure of a standard GRU recurrent unit and its gating operations.

\subsubsection{Attention Mechanism}

To incorporate attention, the hidden representations generated by the recurrent layer are assigned importance scores. The attention mechanism enables the model to produce a weighted representation of the recurrent outputs rather than treating every time step equally.

Given a sequence of hidden states:

\begin{equation}
H = \{h_1,h_2,\ldots,h_T\},
\end{equation}

an attention score for each time step is calculated as:

\begin{equation}
e_t =
v_a^T \tanh(W_a h_t+b_a),
\end{equation}

where $W_a$ and $b_a$ are learnable attention parameters and $v_a$ is the attention vector.

The attention weights are obtained using the softmax function:

\begin{equation}
\alpha_t =
\frac{\exp(e_t)}
{\sum_{k=1}^{T}\exp(e_k)}.
\end{equation}

The resulting weights indicate the relative importance assigned to each hidden representation. The attended representation is computed as:

\begin{equation}
c =
\sum_{t=1}^{T}\alpha_t h_t.
\end{equation}

Here, $c$ represents the attention-weighted context vector.

In the reported CNN--AGRU architecture, the CNN feature extractor consists of two convolutional layers with 32 and 64 filters, respectively. Each convolutional layer uses a $3 \times 3$ kernel, ReLU activation, and a subsequent $2 \times 2$ max-pooling operation. A dropout layer with a rate of 0.3 is applied after convolutional feature extraction.

The CNN output is reshaped into time-step sequences and passed to an AGRU layer with 64 units, configured to return the sequence of hidden representations. The attention mechanism assigns weights to these representations. The attended sequence is then processed by a second AGRU layer with 64 units, configured to return the final output representation. A dropout layer with a rate of 0.3 is applied before the classification output.

The final classification layer uses one sigmoid neuron for binary classification or eleven softmax neurons for multiclass classification.

The CNN--AGRU architecture therefore combines convolutional feature extraction, recurrent representation learning, and attention-based weighting of intermediate representations.

\subsection{Classification Outputs}
\label{subsec:classification-outputs}

The three architectures are evaluated under two classification settings.

\textbf{Binary classification:} The output layer uses one neuron with sigmoid activation to distinguish between benign and malicious traffic. The predicted probability is used to determine the binary class.

\textbf{Multiclass classification:} The output layer uses eleven neurons with softmax activation to predict one of eleven traffic categories, consisting of six benign applications and five malware families.

For multiclass classification, the predicted class probability is obtained using the softmax function:

\begin{equation}
P(y=k\mid x)=
\frac{\exp(s_k)}
{\sum_{j=1}^{K}\exp(s_j)},
\end{equation}

where $s_k$ is the score associated with class $k$, and $K=11$ is the number of output classes.

The same input representations and classification tasks are used to compare CNN, CNN--LSTM, and CNN--AGRU. This enables an evaluation of their performance under flow-level and session-level traffic representations.

\section{Experimental Results and Discussion}
\label{sec:results}

This section presents the experimental results obtained using the CNN, CNN--LSTM, and CNN--AGRU architectures for encrypted network traffic classification. The evaluation considers two traffic representations, Flow+L7 and Session+L7, under binary and multiclass classification settings. The results are compared using accuracy, precision, recall, and F1-score. Confusion matrices are also examined to provide a more detailed view of the classification outcomes.

\subsection{Binary Classification Results}
\label{subsec:binary-results}

Binary classification evaluates the ability of the proposed architectures to distinguish benign network traffic from malicious traffic. Table~\ref{tab:binary-results} reports the classification accuracy obtained by the three architectures using Flow+L7 and Session+L7 representations.

\begin{table}[t]
\centering
\caption{Binary classification accuracy (\%) for the evaluated architectures.}
\label{tab:binary-results}
\begin{tabular}{lcc}
\toprule
\textbf{Model} & \textbf{Flow+L7} & \textbf{Session+L7} \\
\midrule
CNN       & 99.96 & 99.98 \\
CNN--LSTM & 99.97 & 99.98 \\
CNN--AGRU & 99.94 & 99.96 \\
\bottomrule
\end{tabular}
\end{table}

All three architectures achieved binary classification accuracies above 99.9\% for both traffic representations. These results indicate that the evaluated models were able to distinguish benign and malicious samples with high accuracy on the reported test data.

For Flow+L7, CNN--LSTM achieved the highest accuracy of 99.97\%, followed by CNN at 99.96\% and CNN--AGRU at 99.94\%. For Session+L7, CNN and CNN--LSTM both achieved 99.98\%, while CNN--AGRU achieved 99.96\%.

The differences between the architectures are relatively small in the binary classification setting. Therefore, binary accuracy alone does not establish a consistently superior architecture. The multiclass results provide a more discriminative comparison of their classification performance.

\subsubsection{Binary Confusion Matrix Analysis}

\begin{figure*}[t]
    \centering

    \begin{subfigure}{0.32\textwidth}
        \centering
        \includegraphics[width=\linewidth]{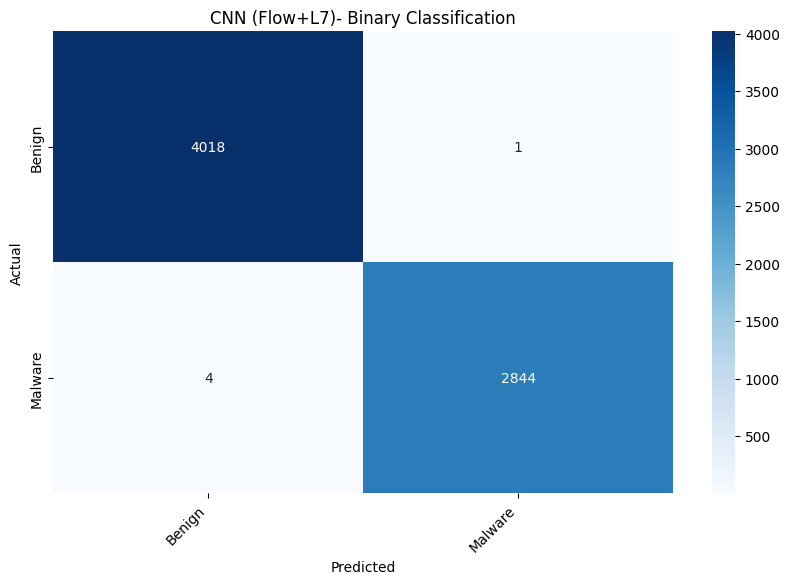}
        \caption{CNN, Flow+L7}
    \end{subfigure}
    \hfill
    \begin{subfigure}{0.32\textwidth}
        \centering
        \includegraphics[width=\linewidth]{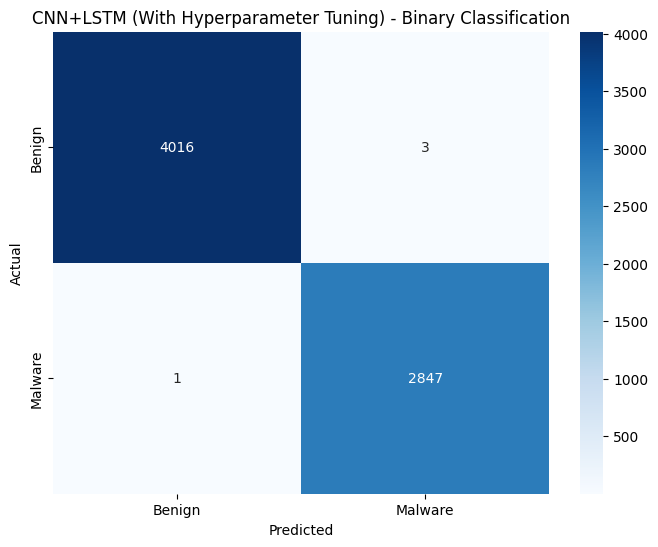}
        \caption{CNN--LSTM, Flow+L7}
    \end{subfigure}
    \hfill
    \begin{subfigure}{0.32\textwidth}
        \centering
        \includegraphics[width=\linewidth]{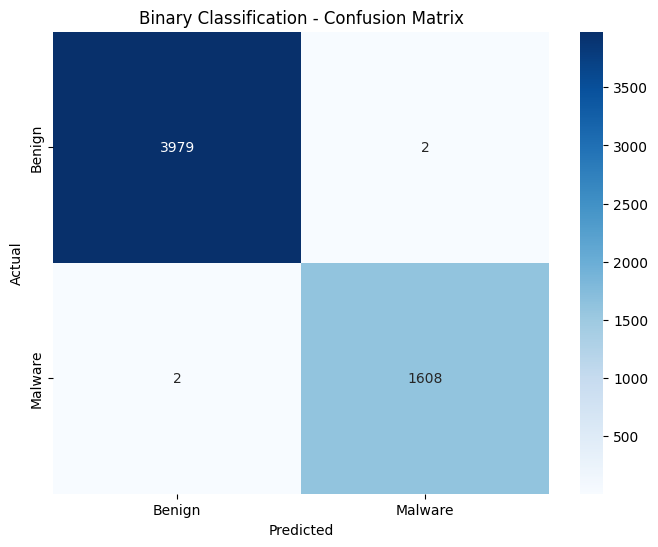}
        \caption{CNN--AGRU, Flow+L7}
    \end{subfigure}

    \vspace{0.25cm}

    \begin{subfigure}{0.32\textwidth}
        \centering
        \includegraphics[width=\linewidth]{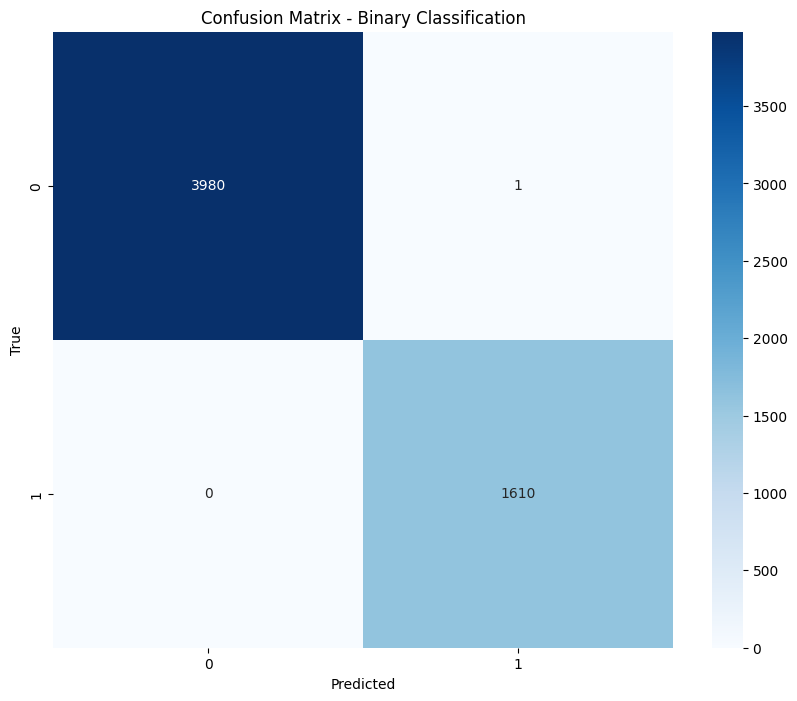}
        \caption{CNN, Session+L7}
    \end{subfigure}
    \hfill
    \begin{subfigure}{0.32\textwidth}
        \centering
        \includegraphics[width=\linewidth]{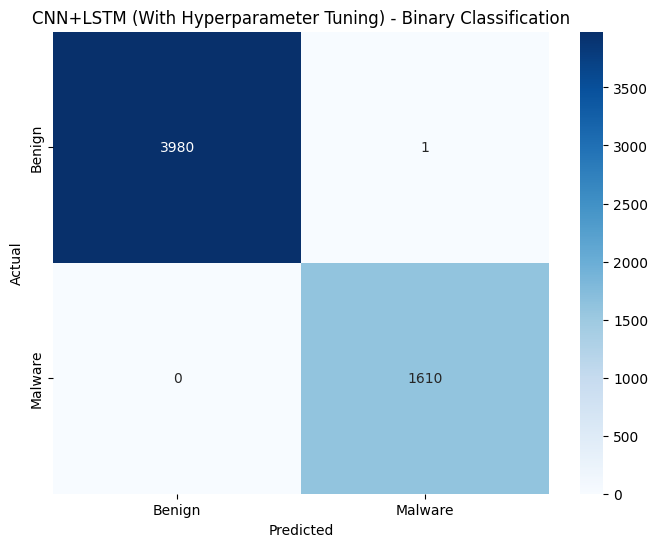}
        \caption{CNN--LSTM, Session+L7}
    \end{subfigure}
    \hfill
    \begin{subfigure}{0.32\textwidth}
        \centering
        \includegraphics[width=\linewidth]{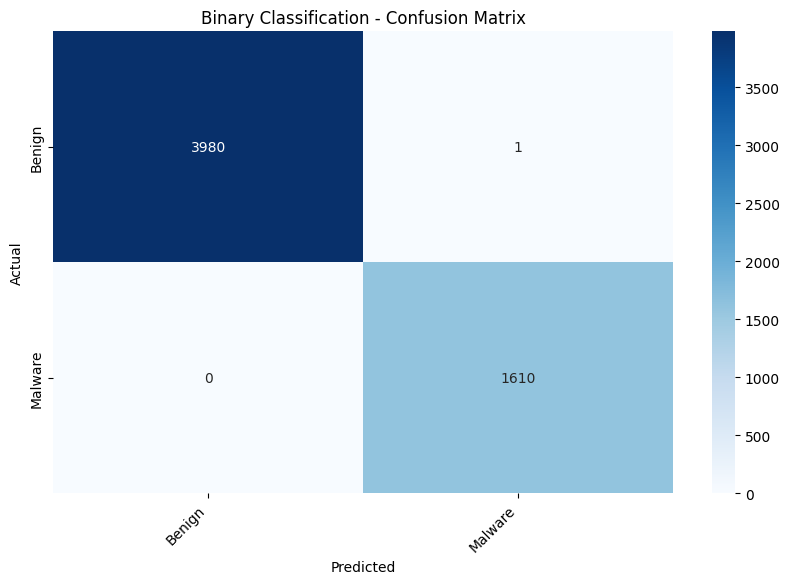}
        \caption{CNN--AGRU, Session+L7}
    \end{subfigure}

    \caption{Binary classification confusion matrices for CNN, CNN--LSTM, and CNN--AGRU using Flow+L7 and Session+L7 representations.}
    \label{fig:binary-confusion}
\end{figure*}

Confusion matrices provide a more detailed representation of classification outcomes by showing the number of correctly and incorrectly classified benign and malware samples. Figure~\ref{fig:binary-confusion} presents the binary confusion matrices for the three architectures. The first row corresponds to Flow+L7, while the second row corresponds to Session+L7.

The confusion matrices complement the accuracy measurements by illustrating the distribution of predictions across the benign and malware categories. They also allow false-positive and false-negative classifications to be examined. These error types are particularly relevant to network security applications, where incorrectly identifying benign traffic as malicious or failing to identify malicious traffic can have different operational consequences.

\subsection{Multiclass Classification Results}
\label{subsec:multiclass-results}

Multiclass classification evaluates the ability of the architectures to identify individual applications and malware families. The task considers eleven observed categories, consisting of six benign applications and five malware families.

Table~\ref{tab:multiclass-results} summarizes the reported multiclass classification performance across the three architectures and two traffic representations.

\begin{table*}[t]
\centering
\caption{Multiclass classification performance for the evaluated architectures and traffic representations (\%).}
\label{tab:multiclass-results}
\begin{tabular}{llcccc}
\toprule
\textbf{Representation} & \textbf{Model} &
\textbf{Accuracy} &
\textbf{Precision} &
\textbf{Recall} &
\textbf{F1-score} \\
\midrule
Flow+L7 & CNN       & 90.45 & 91.20 & 90.10 & 90.65 \\
Flow+L7 & CNN--LSTM & 87.10 & 89.30 & 86.50 & 87.85 \\
Flow+L7 & CNN--AGRU & 94.60 & 95.40 & 94.00 & 94.70 \\
\midrule
Session+L7 & CNN       & 90.99 & 92.10 & 91.50 & 91.80 \\
Session+L7 & CNN--LSTM & 84.28 & 86.20 & 83.50 & 84.80 \\
Session+L7 & CNN--AGRU & 91.34 & 92.50 & 91.20 & 91.80 \\
\bottomrule
\end{tabular}
\end{table*}

\subsubsection{Flow+L7 Results}

For the Flow+L7 representation, CNN achieved a reported multiclass accuracy of 90.45\%, with precision, recall, and F1-score values of 91.20\%, 90.10\%, and 90.65\%, respectively.

CNN--LSTM achieved an accuracy of 87.10\%, with precision of 89.30\%, recall of 86.50\%, and an F1-score of 87.85\%. Its reported accuracy was lower than that of the CNN baseline.

CNN--AGRU achieved the highest reported multiclass performance, with an accuracy of 94.60\%, precision of 95.40\%, recall of 94.00\%, and F1-score of 94.70\%.

Compared with CNN, CNN--AGRU improved the reported multiclass accuracy by 4.15 percentage points. Compared with CNN--LSTM, the improvement was 7.50 percentage points.

These results indicate that CNN--AGRU achieved the strongest reported multiclass performance for the Flow+L7 representation.

\subsubsection{Session+L7 Results}

For the Session+L7 representation, CNN achieved an accuracy of 90.99\%, with precision of 92.10\%, recall of 91.50\%, and F1-score of 91.80\%.

CNN--LSTM achieved an accuracy of 84.28\%, with precision of 86.20\%, recall of 83.50\%, and F1-score of 84.80\%.

CNN--AGRU achieved an accuracy of 91.34\%, precision of 92.50\%, recall of 91.20\%, and F1-score of 91.80\%.

CNN--AGRU achieved the highest reported accuracy for Session+L7, exceeding CNN by 0.35 percentage points and CNN--LSTM by 7.06 percentage points. However, CNN and CNN--AGRU achieved the same reported F1-score of 91.80\%.

The results indicate that the accuracy improvement of CNN--AGRU over CNN is smaller for Session+L7 than for Flow+L7, while the difference relative to CNN--LSTM remains substantial.

\subsubsection{Multiclass Confusion Matrix Analysis}

The multiclass confusion matrices provide a class-level view of the prediction performance. They show how frequently individual application and malware categories are correctly identified and which categories may be confused with one another.

\begin{figure*}[t]
    \centering

    \begin{subfigure}{0.32\textwidth}
        \centering
        \includegraphics[width=\linewidth]{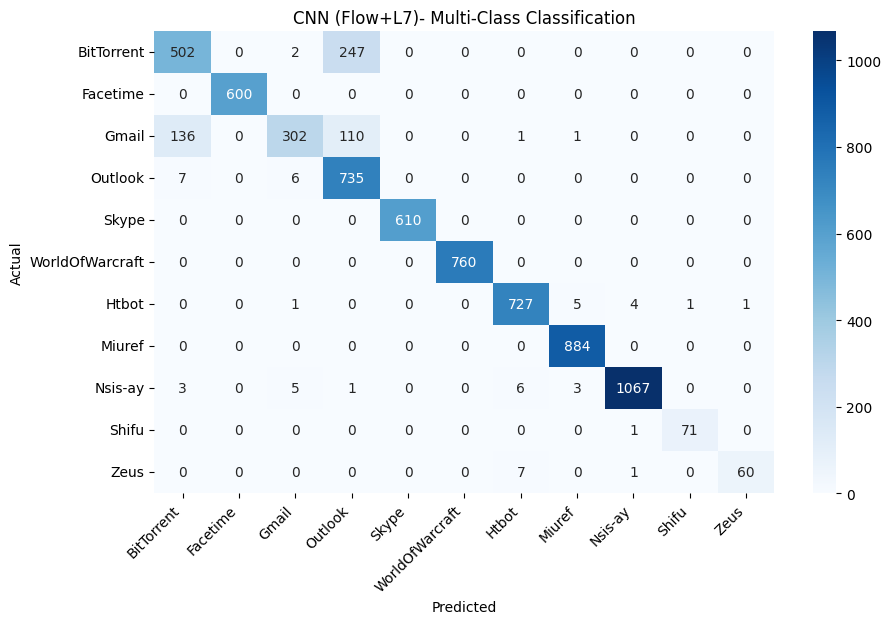}
        \caption{CNN, Flow+L7}
    \end{subfigure}
    \hfill
    \begin{subfigure}{0.32\textwidth}
        \centering
        \includegraphics[width=\linewidth]{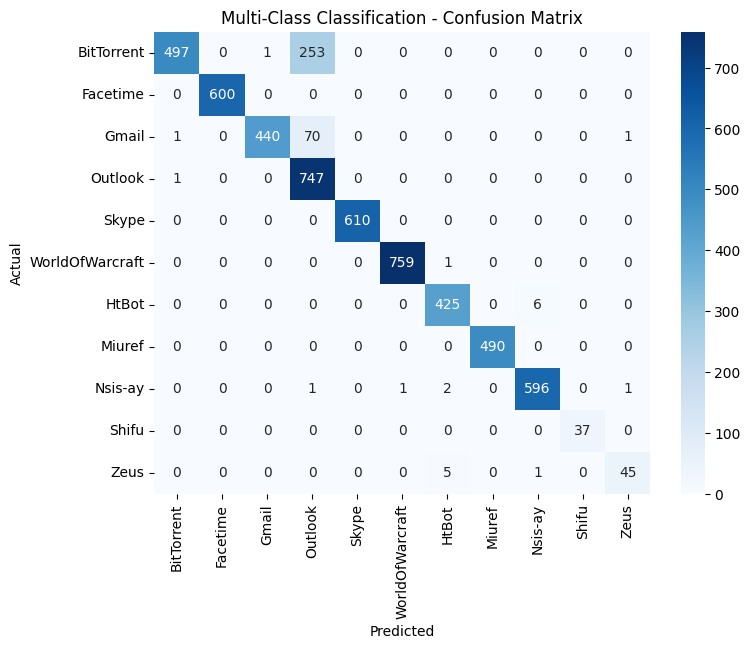}
        \caption{CNN--AGRU, Flow+L7}
    \end{subfigure}
    \hfill
    \begin{subfigure}{0.32\textwidth}
        \centering
        \includegraphics[width=\linewidth]{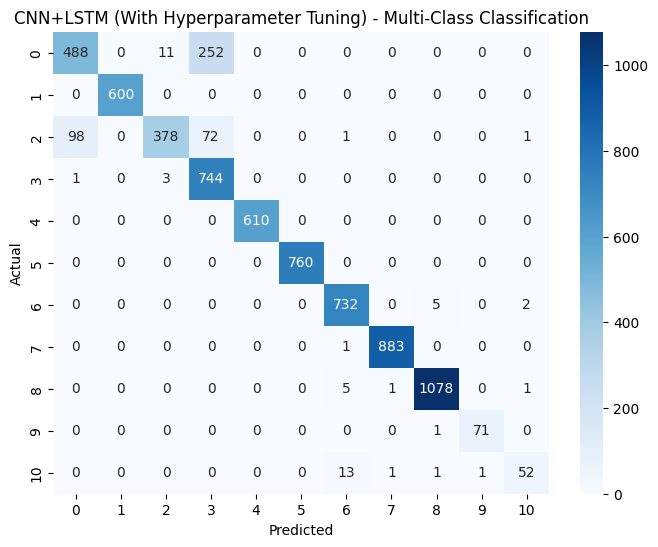}
        \caption{CNN--LSTM, Flow+All}
    \end{subfigure}

    \vspace{0.25cm}

    \begin{subfigure}{0.32\textwidth}
        \centering
        \includegraphics[width=\linewidth]{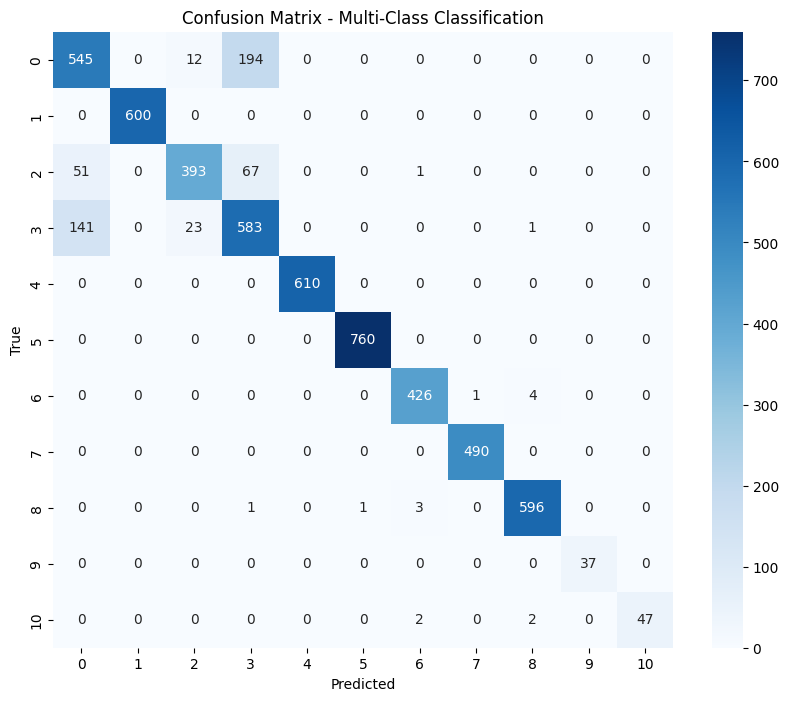}
        \caption{CNN, Session+L7}
    \end{subfigure}
    \hfill
    \begin{subfigure}{0.32\textwidth}
        \centering
        \includegraphics[width=\linewidth]{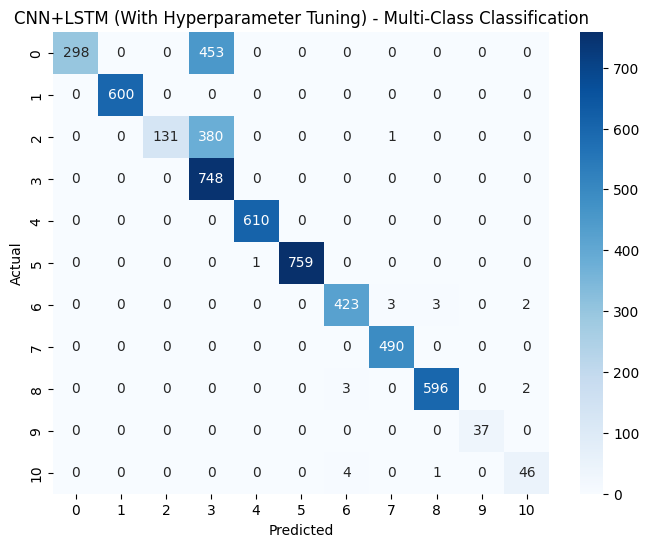}
        \caption{CNN--LSTM, Session+L7}
    \end{subfigure}
    \hfill
    \begin{subfigure}{0.32\textwidth}
        \centering
        \includegraphics[width=\linewidth]{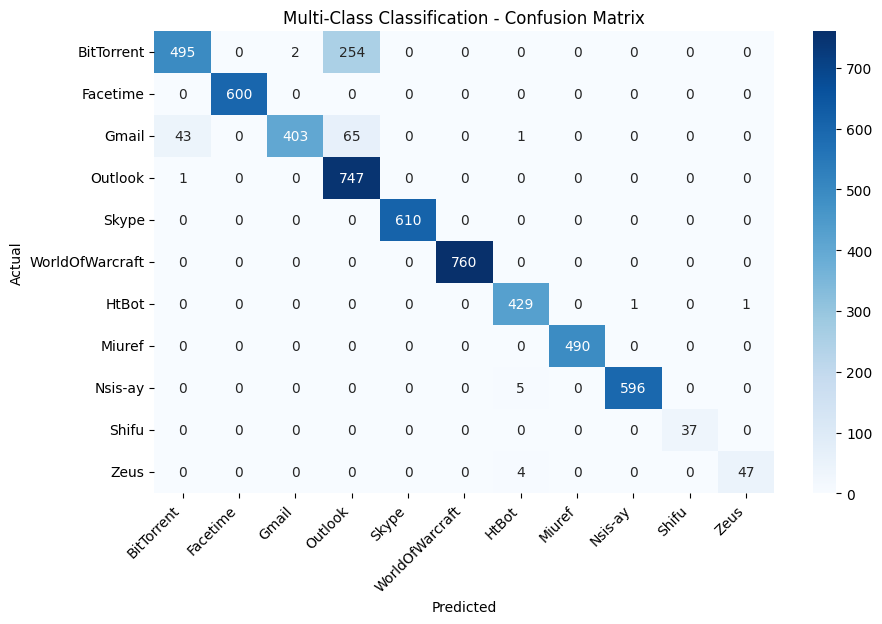}
        \caption{CNN--AGRU, Session+L7}
    \end{subfigure}

    \caption{Available multiclass classification confusion matrices for the evaluated architectures. The CNN--LSTM Flow+All matrix is shown with its original representation label and is not treated as a Flow+L7 result in the quantitative comparison.}
    \label{fig:multiclass-confusion}
\end{figure*}

Figure~\ref{fig:multiclass-confusion} presents the available multiclass confusion matrices. The figure includes matrices for Flow+L7 and Session+L7, as well as an available CNN--LSTM matrix labelled Flow+All. The Flow+All matrix is retained with its original representation label and is not treated as a Flow+L7 result in the quantitative comparison.

The confusion matrices complement the aggregate evaluation metrics by showing the distribution of predictions across individual classes. This is important because overall accuracy may conceal differences in classification performance between categories, particularly when the dataset contains an uneven number of samples per class.

\subsection{Comparative Performance Across Architectures}
\label{subsec:architecture-comparison}

The comparative results reveal different performance patterns across the evaluated architectures.

CNN provides a strong baseline, with multiclass accuracy values of 90.45\% for Flow+L7 and 90.99\% for Session+L7. Its performance is relatively consistent across the two representations.

CNN--LSTM achieves lower multiclass accuracy than the CNN baseline in both settings. The reported accuracy is 87.10\% for Flow+L7 and 84.28\% for Session+L7. Thus, the addition of recurrent sequence modelling does not result in an improvement in the reported multiclass results.

CNN--AGRU achieves the highest reported multiclass accuracy for both representations. Its accuracy reaches 94.60\% for Flow+L7 and 91.34\% for Session+L7. The largest difference between the architectures is observed with Flow+L7.

Table~\ref{tab:accuracy-improvement} summarizes the multiclass accuracy differences between CNN--AGRU and the other architectures.

\begin{table}[t]
\centering
\caption{Multiclass accuracy improvement of CNN--AGRU over the other architectures, expressed in percentage points.}
\label{tab:accuracy-improvement}
\begin{tabular}{lcc}
\toprule
\textbf{Comparison} & \textbf{Flow+L7} & \textbf{Session+L7} \\
\midrule
CNN--AGRU over CNN & +4.15 & +0.35 \\
CNN--AGRU over CNN--LSTM & +7.50 & +7.06 \\
\bottomrule
\end{tabular}
\end{table}

The results suggest that CNN--AGRU is particularly effective for the evaluated multiclass task. However, the comparison does not isolate the individual contribution of the attention mechanism. Additional ablation experiments would be required to determine how much of the observed improvement is attributable specifically to attention rather than to other architectural or training differences.

\subsection{Effect of Traffic Representation}
\label{subsec:representation-comparison}

The two traffic representations provide different levels of traffic aggregation. Flow+L7 represents unidirectional traffic units, whereas Session+L7 combines bidirectional communication.

For CNN, Session+L7 achieves a slightly higher reported multiclass accuracy than Flow+L7, increasing from 90.45\% to 90.99\%. In contrast, CNN--LSTM achieves a higher accuracy with Flow+L7 than with Session+L7, with values of 87.10\% and 84.28\%, respectively.

CNN--AGRU also achieves higher multiclass accuracy with Flow+L7 than with Session+L7. The corresponding values are 94.60\% and 91.34\%.

These observations indicate that the effect of traffic representation is architecture-dependent. The results do not establish that one traffic representation is universally superior across all architectures.

\subsection{Discussion of Findings}
\label{subsec:discussion}

The reported experimental results show that all three architectures achieve high accuracy in binary classification. The multiclass classification task reveals clearer differences between the evaluated models.

CNN provides a competitive baseline across both traffic representations. CNN--LSTM does not improve the reported multiclass performance relative to CNN, despite incorporating recurrent sequence modelling. CNN--AGRU achieves the highest reported multiclass accuracy for both Flow+L7 and Session+L7.

The largest improvement is observed for Flow+L7, where CNN--AGRU achieves 94.60\% accuracy, compared with 90.45\% for CNN and 87.10\% for CNN--LSTM. For Session+L7, CNN--AGRU achieves 91.34\%, compared with 90.99\% for CNN and 84.28\% for CNN--LSTM.

These findings support further investigation of attention-based recurrent architectures for image-based network traffic classification. Nevertheless, the results should be interpreted in the context of the dataset, class distribution, and experimental protocol used in this study. The detailed classification reports contain different support counts across some model evaluations. Therefore, the reported comparison values should not be interpreted as evidence that every architecture was evaluated on an identical set of test samples.

Furthermore, the contribution of the attention mechanism requires controlled ablation experiments, and the generalization of the models should be assessed using independent traffic sources and datasets.

\subsection{Summary}
\label{subsec:results-summary}

The main observations from the reported experiments are summarized as follows:

\begin{itemize}
    \item All three architectures achieved binary classification accuracy above 99.9\% for both Flow+L7 and Session+L7.
    \item CNN--AGRU achieved the highest reported multiclass accuracy for Flow+L7, reaching 94.60\%.
    \item CNN--AGRU also achieved the highest reported multiclass accuracy for Session+L7, reaching 91.34\%.
    \item CNN--LSTM achieved lower multiclass accuracy than CNN for both traffic representations.
    \item The effect of traffic representation varied across architectures, indicating that flow-level and session-level inputs influence the evaluated models differently.
\end{itemize}

Overall, CNN--AGRU achieved the strongest reported multiclass classification performance among the three evaluated architectures. Further validation using the original prediction outputs, controlled ablation experiments, and independent traffic datasets is necessary to establish the robustness and generalizability of these findings.

\section{Limitations and Threats to Validity}
\label{sec:limitations}

Although the experimental results demonstrate promising performance for deep learning-based encrypted network traffic classification, several limitations should be considered when interpreting the findings. These limitations concern dataset coverage, class distribution, traffic representation, model architecture, experimental generalization, and computational requirements.

\subsection{Dataset Coverage}

The evaluation was conducted using the USTC-TFC2016 dataset, which contains a predefined collection of benign applications and malware traffic samples. Although the dataset provides a useful benchmark for network traffic classification, it does not necessarily represent the full diversity of contemporary network environments.

Real-world network traffic may include different application protocols, encryption configurations, network conditions, and evolving malware behaviours. Consequently, the reported results should be interpreted within the scope of the evaluated dataset. Further evaluation on independent and more diverse traffic datasets is necessary to assess the generalization capability of the proposed approach.

\subsection{Class Distribution}

The evaluated traffic categories do not contain equal numbers of samples. In particular, some malware families have substantially fewer available samples than the benign application categories. Such class imbalance can influence the learning process and the resulting classification performance.

Although overall accuracy provides an indication of aggregate performance, it may not fully reflect the ability of a model to recognize underrepresented categories. Class-wise precision, recall, F1-score, and confusion matrices are therefore important for understanding the classification behaviour across individual traffic categories.

\subsection{Traffic Representation and Payload Processing}

The proposed approach uses application-layer payload bytes extracted from flow-level and session-level traffic units. Each payload is standardized to 784 bytes by truncation or zero-padding before being transformed into a grayscale image.

This fixed-length representation provides a uniform input format for the evaluated architectures. However, truncation may discard information from longer traffic units, while zero-padding may introduce repeated patterns for shorter ones. Consequently, the selected representation may not preserve all information contained in the original traffic.

Furthermore, the study focuses on Flow+L7 and Session+L7 representations. The findings therefore do not establish the performance of the evaluated models when using other traffic representations or alternative combinations of packet-layer information.

\subsection{Model Architecture and Attention Mechanism}

The experiments compare CNN, CNN--LSTM, and CNN--AGRU architectures. The reported results show that CNN--AGRU achieves the highest multiclass accuracy among the evaluated configurations. However, the comparison alone does not isolate the contribution of the attention mechanism.

A controlled ablation study comparing a CNN--GRU architecture without attention against the corresponding attention-enhanced architecture would be necessary to quantify the specific contribution of attention. Additional experiments could also investigate the influence of recurrent layer depth, hidden-state dimensionality, and attention configuration.

\subsection{Experimental Generalization}

The reported results are based on the experimental dataset and evaluation procedure used in this study. High classification accuracy on this dataset does not by itself establish equivalent performance on previously unseen network environments.

In particular, traffic samples originating from related captures may share characteristics that are not present in independent network traffic. Therefore, future evaluations should consider capture-level or source-level data partitioning, where related traffic samples are kept within the same partition. Evaluation on independent datasets would provide further evidence of the robustness and generalization capability of the models.

\subsection{Operational and Computational Considerations}

The study primarily focuses on classification performance. A complete assessment of practical deployment would also require measurements of computational cost, memory consumption, inference latency, and throughput.

The CNN--AGRU architecture also requires more computational resources than the CNN and CNN--LSTM configurations, which may limit its suitability for resource-constrained environments such as edge-computing devices. However, a quantitative comparison of computational requirements was not included in the reported experiments.

These factors are particularly relevant for deployment in network monitoring systems, where classification must operate under resource and time constraints. Further investigation is therefore required to determine the suitability of the evaluated architectures for resource-constrained or real-time network security applications.

\subsection{Summary of Limitations}

The main limitations identified in this study are summarized as follows:

\begin{itemize}
    \item The evaluation relies on a single benchmark dataset and does not establish generalization across independent network environments.
    
    \item The dataset contains imbalanced traffic categories, which may affect class-wise classification performance.
    
    \item Fixed-length payload processing may discard information through truncation or introduce padding patterns.
    
    \item The individual contribution of the attention mechanism has not been isolated through a controlled ablation experiment.
    
    \item The computational requirements of CNN--AGRU may limit its suitability for resource-constrained environments, and quantitative efficiency measurements remain necessary.
\end{itemize}

These limitations provide directions for future investigation and define the scope within which the experimental findings should be interpreted.

\section{Conclusion and Future Work}
\label{sec:conclusion}

This study investigated deep learning approaches for encrypted network traffic classification by comparing three architectures: Convolutional Neural Networks (CNNs), a hybrid CNN--Long Short-Term Memory (CNN--LSTM) model, and a hybrid CNN with an Attention-based Gated Recurrent Unit (CNN--AGRU). The primary objective was to evaluate their ability to distinguish benign from malicious network traffic and identify individual traffic categories using the Flow+L7 and Session+L7 representations.

The experimental results demonstrate that the evaluated deep learning models can achieve high classification performance on the USTC-TFC2016 dataset. In binary classification, all three architectures achieved near-perfect accuracy across both traffic representations. For multi-class classification, CNN--AGRU obtained the highest reported accuracy in the Flow+L7 experiments, reaching 94.60

The comparison also highlights the influence of traffic representation on classification performance. Flow-based and session-based inputs produced different classification outcomes, indicating that the granularity at which network traffic is represented can affect the performance of the evaluated architectures. CNN--AGRU achieved the highest multi-class accuracy for both representations, although the improvement over CNN was smaller for Session+L7 than for Flow+L7. These findings indicate that combining convolutional feature extraction with attention-based recurrent modelling is a promising direction for multi-class network traffic classification.

However, the results should be interpreted within the scope of the experimental setting. The evaluation was conducted using a single benchmark dataset, and the reported performance does not by itself establish generalization to unseen network environments or operational deployment conditions. Furthermore, although CNN--AGRU achieved the strongest multi-class results, the binary classification results show that all three architectures performed strongly, without establishing a consistent advantage for CNN--AGRU across every metric and representation.

Overall, this study provides a comparative evaluation of CNN-based and hybrid deep learning architectures for encrypted network traffic classification. It demonstrates the potential of attention-based sequence modelling, particularly for multi-class traffic classification, and provides a foundation for further investigation into more robust, generalizable, and computationally efficient network traffic classification systems.

\subsection{Contributions and Practical Implications}

The main contributions of this study can be summarized as follows:

\begin{itemize}
    \item \textbf{Comparative evaluation of deep learning architectures:}
    The study evaluates CNN, CNN--LSTM, and CNN--AGRU models under binary and multi-class classification settings.

    \item \textbf{Evaluation of traffic representations:}
    Flow+L7 and Session+L7 representations are investigated to examine how different traffic granularities affect classification performance.

    \item \textbf{Application of attention-based recurrent modelling:}
    The CNN--AGRU architecture is explored for encrypted network traffic classification, with the experimental results showing promising performance in multi-class classification.

    \item \textbf{Potential relevance to network security:}
    The findings provide a basis for further research into deep learning-based traffic monitoring and security systems that do not require decryption of encrypted application content.
\end{itemize}

These contributions provide insights into the use of deep learning for identifying benign and malicious traffic and distinguishing application categories. Nevertheless, practical integration into network monitoring or intrusion detection systems requires further evaluation under realistic operational conditions, including independent traffic sources and computational constraints.

\subsection{Future Work}

Several research directions can extend the findings of this study and address the limitations identified in the experimental evaluation.

\begin{itemize}
    \item \textbf{Evaluation on real-world network traffic:}
    Future work should evaluate the proposed architectures using live network traffic and additional datasets collected from diverse network environments. Evaluation should also consider capture-level or source-level data partitioning to reduce the possibility of related traffic samples appearing across different data partitions. This would help assess the ability of the models to generalize to changing traffic patterns, previously unseen applications, and emerging threats.

    \item \textbf{Optimization for edge computing:}
    Since the CNN--AGRU architecture requires additional computational resources compared with simpler CNN-based models, future research could investigate lightweight architectures, model compression, pruning, and quantization. These techniques could help make the models more suitable for resource-constrained environments, including IoT and edge devices.

    \item \textbf{Adversarial robustness:}
    Further experiments should investigate the resilience of the proposed models against adversarial manipulation and traffic obfuscation techniques. Such evaluations would help determine whether changes in observable traffic characteristics can cause incorrect classifications and identify strategies for improving model robustness.

    \item \textbf{Hybrid architectures with Graph Neural Networks:}
    An additional research direction is to combine CNN--AGRU with Graph Neural Networks (GNNs). Graph-based representations could capture relationships among network flows, sessions, hosts, and communication patterns, potentially supporting more comprehensive and hierarchical traffic classification.

    \item \textbf{Evaluation of operational performance:}
    Future studies should measure inference latency, throughput, memory consumption, and computational requirements under realistic traffic loads. These measurements are necessary to determine the feasibility of deploying the models in practical network monitoring and intrusion detection environments.

    \item \textbf{Ablation study of the attention mechanism:}
    A controlled ablation study should compare the CNN--AGRU architecture with a corresponding CNN--GRU model without attention. This would help isolate the contribution of the attention mechanism and determine its specific effect on multi-class classification performance.
\end{itemize}

\subsection{Final Remarks}

The experimental findings indicate that deep learning, particularly hybrid architectures incorporating attention-based recurrent components, offers a promising approach to encrypted network traffic classification. The CNN--AGRU model achieved the highest multi-class accuracy in the reported Flow+L7 and Session+L7 comparisons. However, further validation is necessary to establish its reliability across independent datasets and real-world network environments.

Future research focused on generalization, computational efficiency, adversarial robustness, controlled evaluation of attention mechanisms, and integration with graph-based learning techniques could further improve the effectiveness of these approaches. Such developments may contribute to more adaptable and reliable network traffic classification systems for modern cybersecurity applications.

\bibliographystyle{IEEEtran}
\bibliography{references}

\end{document}